\documentclass[lettersize,journal]{IEEEtran}
\usepackage{amsmath,amsfonts}
\usepackage{algorithmic}
\usepackage{algorithm}
\usepackage{array}
\usepackage[caption=false,font=normalsize,labelfont=sf,textfont=sf]{subfig}
\usepackage{textcomp}
\usepackage{stfloats}
\usepackage{url}
\usepackage{verbatim}
\usepackage{graphicx}
\usepackage{cite}
\begin{document}

\title{Hug the Sky, Not Blanket It: Mission-Driven Hugging Coverage for 6G Low-Altitude Wireless Networks}

\author{Hao Xie,~\IEEEmembership{Member,~IEEE,} Wei Feng,~\IEEEmembership{Senior Member,~IEEE,} Daxin Tian,~\IEEEmembership{Fellow,~IEEE,} \\ Yunfei Chen,~\IEEEmembership{Fellow,~IEEE,} Qingqing Wu,~\IEEEmembership{Senior Member,~IEEE,} Baoquan Ren, Yuguang Fang,~\IEEEmembership{Fellow,~IEEE}
\thanks{

Hao Xie and Wei Feng are
with the Department of Electronic Engineering, State Key Laboratory of
Space Network and Communications, Tsinghua University, Beijing 100084,
China (e-mail: haoxie@mail.tsinghua.edu.cn; fengwei@tsinghua.edu.cn).

Daxin Tian is with the State Key Laboratory of Intelligent Transportation
System, Beijing Key Laboratory for Cooperative Vehicle Infrastructure Systems
and Safety Control, School of Transportation Science and Engineering, Beihang
University, Beijing 100191, China (e-mail: dtian@buaa.edu.cn).

Yunfei Chen is with the Department of Engineering, Durham University,
DH1 3LE Durham, U.K. (e-mail: yunfei.chen@durham.ac.uk).

Qingqing Wu is with the Department of Electronic Engineering, Shanghai Jiao Tong University, Shanghai 200240, China (e-mail: qingqingwu@sjtu.edu.cn).

Baoquan Ren is with China Electronic System Engineering Company, Beijing 100141, China (e-mail: renbq88@126.com).

Yuguang Fang is with Hong Kong JC STEM Laboratory of Smart City and the Department of Computer Science, City
University of Hong Kong, Hong Kong (e-mail: my.fang@cityu.edu.hk).
}
}



\maketitle

\begin{abstract}
The emerging low-altitude economy (LAE) is creating unprecedented demand for reliable, high-rate connectivity for large-scale low-altitude aircraft (LAA) operations. Meeting this demand calls for efficient three-dimensional (3D) coverage in sixth-generation (6G) low-altitude wireless networks (LAWNs). Terrestrial cellular networks provide a natural foundation for LAWNs, but follow a blanket coverage logic under which the network alone bears the full burden of eliminating coverage holes. In 3D low-altitude airspace, this logic becomes increasingly inefficient as coverage must be maintained regardless of where and when communication demand arises. We argue that low-altitude coverage should \emph{hug} the sky, not blanket it. This perspective stems from the mission-driven nature of LAA operations: predefined missions and routes make mobility and communication demand more predictable, while certain services allow transmission to be deferred or shifted in space. Building on this insight, we propose \emph{Hugging Coverage}, a new coverage paradigm based on bidirectional network--LAA adaptation. Rather than maintaining ubiquitous coverage, the network dynamically forms demand-shaped \emph{Oases} where and when communication demand is anticipated. Informed of these service opportunities, LAA platforms proactively adjust their flight and transmission behavior within mission constraints to exploit the Oases. Simulation results show that Hugging Coverage nearly eliminates beam overlap, raises the peak achievable rate from under 10 Mbps to over 500 Mbps, and improves mean LAA throughput over sevenfold.
\end{abstract}

\begin{IEEEkeywords}
Bidirectional network--LAA adaptation, Hugging Coverage, low-altitude aircraft (LAA), low-altitude economy, low-altitude wireless networks (LAWNs).
\end{IEEEkeywords}

\section{Introduction}

\IEEEPARstart{R}{apid} development of the low-altitude economy (LAE) is accelerating the deployment of low-altitude aircraft (LAA) for logistics, inspection, emergency response, urban mobility, and low-altitude traffic management~\cite{sheng2025agile}. These applications require reliable connectivity for operational control and status exchange, together with high-rate communication for mission-generated payload data. Efficient coverage in sixth-generation (6G) low-altitude wireless networks (LAWNs) is therefore essential for supporting diverse, mission-driven LAE services~\cite{sheng2025agile,zte}.

Terrestrial cellular networks provide a natural foundation for LAWNs~\cite{cellular,wang2026shared}. Their coverage, however, follows a long-standing blanket logic. The network alone bears the burden of eliminating coverage holes, so that anyone can be served anywhere, anytime. This logic fits three-dimensional (3D) low-altitude airspace poorly. It introduces serious challenges in altitude-dependent coverage, multi-cell visibility, association, and interference management~\cite{what,Network-Connected}. More fundamentally, it forces the network to blanket large volumes of sky regardless of demand, causing extensive multi-cell overlap and severe resource waste even in regions with little or no communication demand.

Prior studies have improved aerial connectivity through network-side coverage adaptation, trajectory optimization, and predictive or on-demand communication mechanisms~\cite{AntennaUptilt,TrajectoryDesign,predictive,OnDemandCoverage}. However, they largely operate within the blanket logic and target specific communication, mobility, or resource allocation problems. They neither question the coverage logic itself nor coordinate network resources with flexible LAA demand.

Compared with terrestrial users, LAA mobility and communication demand are far more deterministic and structured, because LAA operations follow predefined missions, routes, operating regions, and task phases. Even when exact future trajectories and traffic requests are unknown, partial trajectory information, mission context, and historical observations can reveal useful spatio-temporal demand patterns~\cite{predictive}. Moreover, when service requirements permit, communication can be deferred in time or shifted to another location. This predictability and deferrability allow the coverage logic itself to change. Coverage holes need not be eliminated everywhere, provided that demand can be shaped to meet the coverage actually provided.

Motivated by these observations, we argue that low-altitude coverage should \emph{hug} the sky, not blanket it. We propose \emph{Hugging Coverage}, a prediction-informed coverage pattern built on bidirectional network--LAA adaptation. It replaces the unilateral network-side burden with mutual adaptation. Coverage holes are deliberately allowed where demand is absent. The network translates probabilistic spatio-temporal demand estimates into demand-shaped \emph{Oases} that provide coverage when and where needed, and informs LAA platforms of them. LAA platforms, in turn, proactively adjust their flight and transmission behavior within mission constraints to exploit the Oases and bypass uncovered regions. A case study under identical deployment and traffic conditions shows that Hugging Coverage virtually eliminates beam overlap, raises the peak achievable rate from under 10 Mbps to over 500 Mbps, and improves the mean LAA throughput over sevenfold.

\section{Coverage Challenges for LAE}
\label{sec:challenges}

Since the second generation (2G), cellular networks have followed the same coverage logic. Base stations (BSs) are deployed and configured so that their cells jointly blanket the service area. The network unilaterally eliminates coverage holes, so that anyone can be served anywhere, anytime. We refer to this pattern as \emph{Blanket Coverage}. Carried through the fifth generation (5G) and 5G-Advanced (5G-A), it has also become the primary means of covering low-altitude airspace.

\begin{figure*}[ht]
	\centering
	\includegraphics[width=0.73\textwidth]{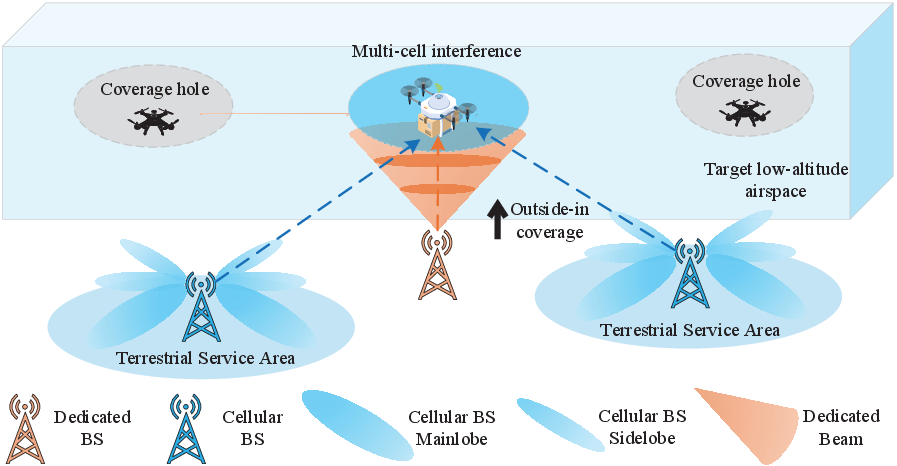}
	\caption{Illustration of the outside-in coverage geometry
		in LAWNs, highlighting
		coverage holes and multi-cell interference.}
	\label{fig:system_model}
\end{figure*}

Extending this coverage logic into 3D
low-altitude airspace, however, introduces a fundamental
geometric difficulty. As illustrated in Fig.~\ref{fig:system_model}, terrestrial
BSs are typically located within their service areas and
radiate outward from relatively central positions, whereas
ground-based BSs must cover the target low-altitude airspace
from below and outside. Since electromagnetic
beams diverge from their sources, their coverage footprints
vary with altitude, making seamless 3D coverage difficult.
We refer to this geometric challenge as the
\emph{Outside-In Coverage Dilemma}. Although LAA-mounted
BSs can alleviate this dilemma by providing coverage from
within the airspace, their limited endurance and operational
constraints restrict sustained large-scale deployment.

\begin{figure}[ht]
	\centering
	\includegraphics[width=0.45\textwidth]{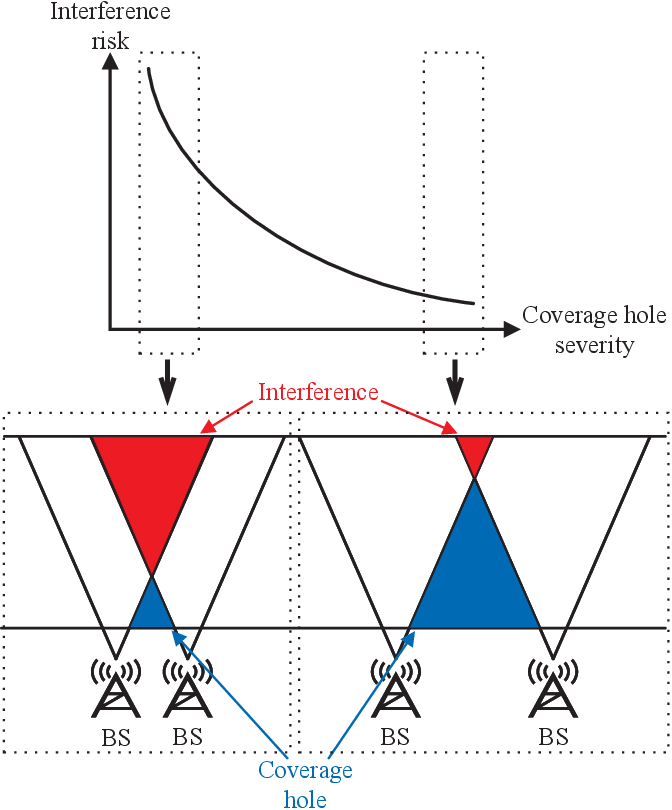}
	\caption{Illustration of the dual challenge of coverage holes
		and interference under the Outside-In Coverage Dilemma.}
	\label{fig:dual_challenge}
\end{figure}

Consequently, Blanket Coverage faces a dual challenge of
coverage holes and interference, as illustrated in
Fig.~\ref{fig:dual_challenge}. The Outside-In Coverage
Dilemma creates a tradeoff between the two.
If neighboring beams are narrowed or separated to suppress
interference, coverage holes may arise. If beams are expanded
to eliminate holes, interference can increase instead. Strong line-of-sight
(LOS) propagation further aggravates this tradeoff, turning
air-ground propagation from friend to foe. The LOS-dominated
air-ground channel has a much smaller path-loss exponent
than typical terrestrial channels, so signals from multiple
BSs remain strong over long distances, potentially causing
severe multi-cell interference.

\subsection{Coverage Holes}
Terrestrial cellular BSs are primarily configured to serve
ground users, with their mainlobes typically directed
downward. LAA platforms therefore often rely on irregular
sidelobe coverage, resulting in fragmented low-altitude
coverage with frequent holes. Holes can
also arise by design when neighboring cells are staggered to suppress
interference. Dedicated BSs with upward-directed mainlobes can fill these
holes, but require additional infrastructure.

\subsection{LOS-Dominated Multi-Cell Interference}

Eliminating coverage holes requires BS coverage regions to overlap. In
low-altitude airspace, overlap readily becomes interference, because LOS
air-ground propagation keeps signals from multiple BSs significant. In
dense-urban environments, the LOS probability can approach $0.95$ at
$300~\mathrm{m}$ altitude for a $150~\mathrm{m}$ horizontal BS--LAA
separation~\cite{lineofsight}. Measurements report LOS and non-line-of-sight
path-loss exponents of approximately $2.0/2.9$ in Urban Macro and $2.1/3.2$ in
Urban Micro street-canyon scenarios~\cite{PathLoss}, considerably smaller than
those of typical terrestrial channels. Such slow attenuation turns overlapping
coverage into significant multi-cell exposure.

Multi-cell exposure affects the downlink and the uplink through different
mechanisms. In the downlink, an LAA exposed to multiple BSs receives strong
signals from neighboring cells, which degrades the
signal-to-interference-plus-noise ratio (SINR). Field measurements show that,
at a $5$th-percentile synchronization signal block reference signal received
power of about $-92~\mathrm{dBm}$, the SINR decreases from about
$8~\mathrm{dB}$ at ground level to $-2~\mathrm{dB}$ at
$300~\mathrm{m}$~\cite{ChinaMobile3DCoverage}. In the uplink, interference to
neighboring BSs additionally depends on the LAA transmit beamwidth and the BS
reception configuration. Prior work reports a $5$--$10~\mathrm{dB}$ elevation
in uplink interference from aerial terminals to ground stations in
low-altitude scenarios~\cite{sheng2025agile}.

Although higher altitude increases propagation distance and path loss, greater
LOS visibility can still increase the number of significant interferers,
reducing LAA coverage probability and throughput~\cite{WangBSCooperation}.
Multi-cell exposure can also destabilize serving-cell association and trigger
frequent handovers~\cite{zte}.

\subsection{Resource Inefficiency and Diminishing Returns}

Under Blanket Coverage, eliminating residual holes may require additional BS
deployment or expanded coverage, which further increases overlap and resource
consumption. Coverage is also maintained regardless of where communication
demand actually occurs, so resources are consumed in regions with little or no
active traffic. As the remaining uncovered areas shrink, further reduction
yields diminishing returns. The marginal coverage gain decreases, while
deployment and coordination effort keeps increasing.

These limitations become increasingly pronounced as coverage expands across
large 3D low-altitude airspace, particularly when communication demand is
concentrated in only a fraction of space and time. This mismatch motivates a
revisit of the underlying coverage paradigm.

\section{Rethinking the Blanket Coverage Paradigm}
\label{sec:rethinking}

The dual challenge examined in Section~\ref{sec:challenges} is not an
engineering oversight. It is a symptom of the coverage logic itself. As long
as the network alone is responsible for eliminating coverage holes everywhere,
holes and interference trade off against each other, and resources are
consumed regardless of where demand arises. Rethinking low-altitude coverage
therefore requires revisiting how the responsibility for matching coverage
supply with communication demand should be distributed between the network and
LAA platforms. The mission-driven nature of LAA operations makes such a change
possible.

\subsection{Must the Network Unilaterally Shoulder the Full Coverage Burden?}

Under the blanket logic, the answer is yes. The historical
Anyone--Anywhere--Anytime vision aimed to make network access transparent to
users. Users are never expected to adapt to the network. Instead, the network
mitigates every coverage hole through its own deployment and configuration. As
discussed in Section~\ref{sec:challenges}, this principle has remained
largely unchanged from 2G to 5G and 5G-A, and it continues to shape
emerging 6G network design.

Blanket Coverage thus places the responsibility for accommodating
communication demand primarily on the network, which must provide coverage
wherever demand may arise. As the service area expands from the ground into 3D
airspace, this burden grows sharply. The network must blanket an ever-larger
volume of sky against interference and diminishing returns, even when demand
occupies only a small fraction of space and time.

\subsection{Is LAA Demand Predictable and Deferrable?}

Yes, and this is exactly what relieves the unilateral burden. Mission-driven
LAA operations differ fundamentally from terrestrial traffic in both
predictability and deferrability.

On the one hand, LAA mobility and communication demand are shaped by mission
execution and exhibit stronger spatio-temporal structure than conventional
terrestrial traffic. Even without exact future trajectories, mission context
and historical observations can reveal where and when demand is likely to
arise.

On the other hand, when service requirements permit, demand need not be served
immediately at its original location and time. It can be deferred, or shifted
to where network capability is available. Demand is thus no longer a fixed
constraint that the network must passively accommodate. It becomes a flexible
quantity that can be shaped.

\subsection{From Blanket to Hug: Why Not Adapt to Each Other?}
Mission-driven predictability and deferrability make it possible to change the
coverage logic itself. Because demand is predictable, the network can
configure coverage proactively around anticipated demand rather than
maintaining it everywhere. Because demand is deferrable, LAA platforms can
exploit their limited flight and transmission flexibility to align with the
coverage actually provided. The network thus adapts coverage to demand, and
LAA platforms adapt demand to coverage, so that the responsibility for
matching the two is shared rather than borne by the network alone. Instead of
blanketing the sky, the network can hug it. Table~\ref{tab:coverage_comparison} summarizes the key distinctions between the two coverage patterns in terms of network configuration, LAA connectivity,
and resource utilization. This bidirectional network--LAA
adaptation underlies the Hugging Coverage pattern detailed in
Section~\ref{sec:hugging}.

\begin{table*}[t]
	\centering
	\caption{Comparison of Blanket Coverage and Hugging Coverage.}
	\label{tab:coverage_comparison}
	\renewcommand{\arraystretch}{1.3}
	\begin{tabular}{|>{\centering\arraybackslash}m{0.20\textwidth}
			|>{\centering\arraybackslash}m{0.34\textwidth}
			|>{\centering\arraybackslash}m{0.34\textwidth}|}
		\hline
		\textbf{Dimension} &
		\textbf{Blanket Coverage} &
		\textbf{Hugging Coverage} \\
		\hline
		Network Configuration &
		Static, full-area coverage &
		Dynamic, demand-shaped coverage \\
		\hline
		LAA Connectivity &
		Anyone--Anywhere--Anytime access &
		Behavioral adaptation to available coverage \\
		\hline
		Resource Utilization &
		Consumption for unnecessary coverage &
		Concentration on anticipated demand \\
		\hline
	\end{tabular}
\end{table*}

\section{Hugging Coverage}
\label{sec:hugging}
Hugging Coverage turns this principle into a concrete coverage pattern.
Coverage holes are deliberately allowed where demand is absent, and service is
organized into demand-shaped Oases. The network configures the Oases according
to anticipated demand and informs LAA platforms of the resulting service
opportunities. LAA platforms, in turn, adapt their flight and transmission
behavior to exploit the Oases and bypass uncovered regions.

\begin{figure}[ht]
	\centering
	\includegraphics[width=0.46\textwidth]{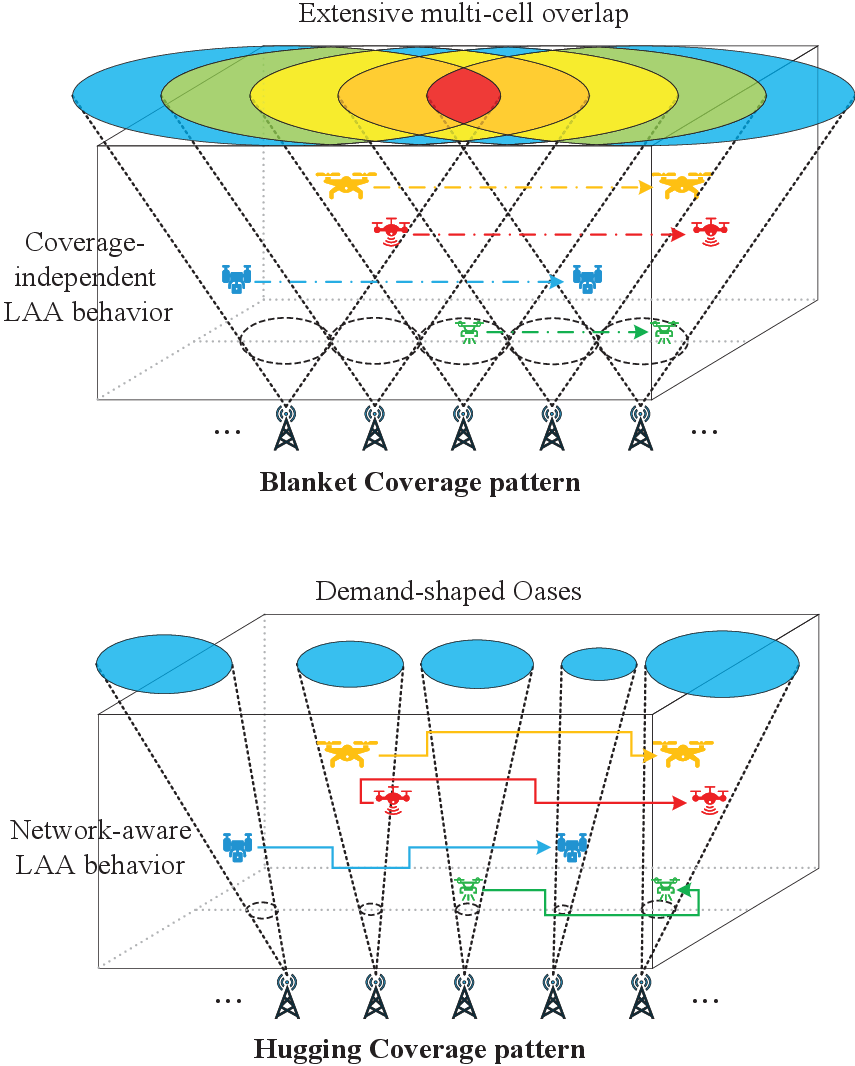}
	\caption{Comparison of Blanket Coverage and Hugging Coverage patterns.}
	\label{fig:coverage_paradigm_comparison}
\end{figure}

An Oasis is a spatio-temporal region activated when and where demand is
anticipated, within which the network provides a specified communication
capability. Oases may overlap when required by LAA demand or network
constraints, while unnecessary overlap is reduced through coordinated
configuration. Fig.~\ref{fig:coverage_paradigm_comparison} compares the
Blanket Coverage and Hugging Coverage patterns.

\begin{figure*}[ht]
	\centering
	\includegraphics[width=0.95\textwidth]{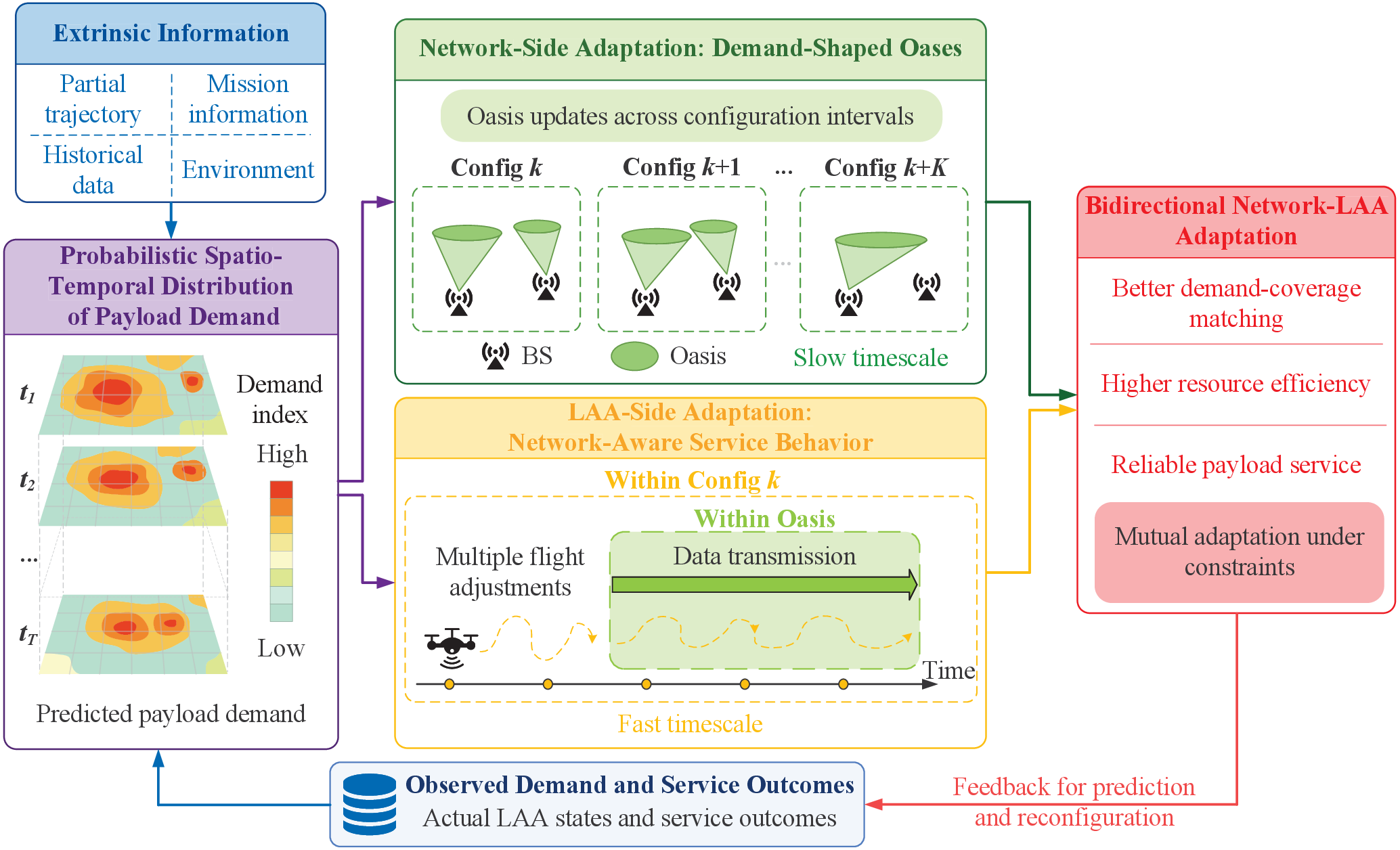}
	\caption{Main framework of Hugging Coverage.}
	\label{fig:hugging_framework}
\end{figure*}

Fig.~\ref{fig:hugging_framework} summarizes the overall framework, which
links probabilistic demand estimation, slow-timescale Oasis configuration,
faster LAA-side adaptation, and feedback-driven reconfiguration. These
components are detailed in the remainder of this section.

\subsection{Service Classification}

\begin{figure}[h]
	\centering
	\includegraphics[width=0.5\textwidth]{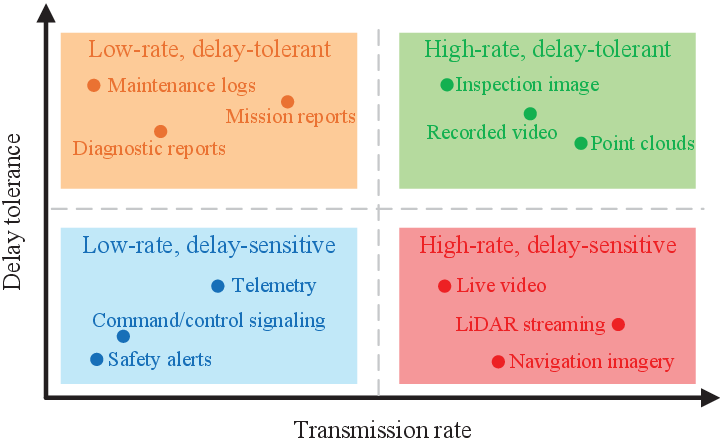}
	\caption{Qualitative distribution of representative LAA
		communication services according to transmission-rate
		requirements and delay tolerance, highlighting variations
		within each service class.}
	\label{fig:service_classification}
\end{figure}

LAE communication services can be classified according to their
transmission-rate requirements and delay tolerance rather than
application functions. Table~\ref{tab:hugging_service_scope}
summarizes four representative classes, while
Fig.~\ref{fig:service_classification} illustrates the diversity
of communication requirements within each class.
A single mission may involve multiple service classes.

\begin{table*}[t]
	\centering
	\caption{Classification of LAA communication services.}
	\label{tab:hugging_service_scope}
	\renewcommand{\arraystretch}{1.3}
	\begin{tabular}{|>{\centering\arraybackslash}m{0.2\textwidth}
			|>{\centering\arraybackslash}m{0.3\textwidth}
			|>{\centering\arraybackslash}m{0.3\textwidth}|}
		\hline
		\textbf{Service Class} &
		\textbf{Characteristics} &
		\textbf{Representative Services} \\
		\hline
		Low-Rate, Delay-Sensitive Services&
		Low rate; strict latency; high reliability &
		Command and control signaling, safety alerts, and telemetry \\
		\hline

		High-Rate, Delay-Sensitive Services&
		High rate; strict latency; limited flexibility &
		Live video, LiDAR streaming, and navigation imagery \\
		\hline

		High-Rate, Delay-Tolerant Services&
		High data volume; flexible transmission in space and time &
		Inspection images, point clouds, and recorded video \\
		\hline

		Low-Rate, Delay-Tolerant Services&
		Low data volume; flexible reporting time &
		Maintenance logs, diagnostic reports, and mission reports \\
		\hline
	\end{tabular}
\end{table*}

Among them, \emph{high-rate, delay-tolerant services} are the
primary target of Hugging Coverage, because their large data
volumes and flexible deadlines provide the spatio-temporal
flexibility required for Oasis-based configuration. 
Other service classes may also benefit from Oases
when their latency and reliability requirements
can be satisfied.

\subsection{Probabilistic Spatio-Temporal Distribution of Payload Demand}
Partial trajectory information, mission context, historical observations, and
environmental information can reveal regularities in LAA operations without
determining the exact future trajectory of each platform. Exploiting the
predictability identified in Section~\ref{sec:rethinking}, Hugging Coverage
uses such extrinsic information to estimate where and when high-rate payload
transmission is likely to occur, rather than predicting each transmission
request at an exact location and time.

This distribution represents communication demand rather than mere LAA
presence. Delay-tolerant payload demand may arise at one location and be
served later elsewhere. It therefore also depends on mission progress,
accumulated data, delivery deadlines, and feasible transmission opportunities.
The demand profile may further specify capacity and reliability requirements,
and it is updated using LAA states and service outcomes before subsequent
Oasis configuration.

\subsection{Network-Side Adaptation: Demand-Shaped Oases}

The predicted payload-demand distribution is translated into an Oasis
configuration that specifies where, when, and with what capability payload
service is provided. Each Oasis is characterized by its spatial extent,
activation interval, and service capability, all set according to anticipated
demand and prediction uncertainty.

Oases are formed through coordinated BS selection, beam configuration, and
radio-resource allocation. Resources are concentrated around relevant demand,
while unnecessary overlap and service activation in low-demand regions are
limited. The configuration remains stable within each network interval and
provides predictable service opportunities for faster LAA-side adaptation. It
is then shared with LAA platforms, so that they know in advance where and when
service will be available and can plan their adaptation accordingly.

\subsection{LAA-Side Adaptation: Network-Aware Service Behavior}

Informed of the Oasis configuration, LAA platforms proactively reshape their
demand instead of expecting coverage to follow them. For delay-tolerant
services, an LAA may defer data transmission until a suitable Oasis becomes
available, subject to its service deadline. It may also decelerate, detour, or
hover within its mission-permitted flexibility to better align with service
opportunities. In effect, LAA platforms exploit the Oases and bypass the
regions left uncovered.

All adaptations remain subject to mission, safety, and onboard-resource
constraints. They exploit only limited flexibility and do not substantially
alter mission execution.

\subsection{Bidirectional Adaptation Principle}

At the system level, the two adaptation directions are coupled. Oasis
configuration responds to anticipated communication demand, while LAA behavior
responds to available service opportunities.

The two sides operate asymmetrically across multiple timescales. The network
updates the overall Oasis configuration relatively slowly, whereas LAA
platforms perform multiple flight and transmission adjustments within each
configuration interval. This multi-timescale design avoids frequent
network-wide reconfiguration, at the cost of additional signaling and
computation. Neither side fully follows the other. Both exploit limited
flexibility under their respective constraints. Feedback from observed demand
and service outcomes supports subsequent prediction and reconfiguration,
closing the loop between coverage supply and communication demand.

The Hugging Coverage principle is not tied to terrestrial infrastructure.
Beyond effective ground coverage, satellite systems with steerable
phased-array antennas can provide demand-shaped service for high-rate,
delay-tolerant traffic. The same principle applies to dedicated aerial
platforms, such as LAA-mounted BSs deployed for low-altitude
coverage~\cite{SAGIN}.

\section{A Case Study}
\label{sec:case}

We compare Blanket Coverage and Hugging Coverage under identical deployment,
radio parameters, mission tasks, and payload traffic, so that any performance
difference can be attributed to the coverage pattern itself. Hugging Coverage
is instantiated with predefined LAA trajectories and beam-based Oases,
following the bidirectional adaptation process of Section~\ref{sec:hugging}.

\subsection{System Setup}

We consider 10 LAA platforms operating along predefined mission trajectories
within a $10~\mathrm{km}\times1~\mathrm{km}$ core region at altitudes from
$120~\mathrm{m}$ to $1000~\mathrm{m}$. Ground BSs follow a hexagonal
deployment with an inter-BS spacing of $1000~\mathrm{m}$ and an antenna height
of $25~\mathrm{m}$. To mitigate edge effects, the deployment is extended by
$2.5~\mathrm{km}$ on each side in the $x$-direction and $3.5~\mathrm{km}$ on
each side in the $y$-direction. Reported statistics are restricted to the core
region.

Each BS activates at most one steerable up-tilted mainlobe beam per network
configuration instant, and its 3D coverage region is modeled as a cone. The
full beamwidth ranges from $5^{\circ}$ to $161.33^{\circ}$, and the steering
angle ranges from $-80.66^{\circ}$ to $+80.66^{\circ}$ relative to the
vertical direction. Each BS has a maximum transmit power of $80~\mathrm{W}$
and a bandwidth of $20~\mathrm{MHz}$. Under frequency division, bandwidth is
divided among overlapping beams and then shared by the LAA platforms served by
each beam. The achievable data rate is evaluated using the Shannon capacity
model. The LAA receive antenna has an effective aperture of
$0.01~\mathrm{m}^{2}$ and a noise temperature of $290~\mathrm{K}$. Continuous
full-buffer traffic is assumed.

Performance is evaluated using the spatial distributions
of beam overlap and achievable data rate, together with
the time-averaged throughput of each LAA. The latter is
calculated over each LAA's actual flight duration, and
the mean across all LAA platforms is also reported.

\subsection{Coverage Implementation}

Under Blanket Coverage, the network unilaterally blankets the designated
low-altitude airspace. BS beams provide service across the whole region,
regardless of where and when demand arises. Each LAA follows its predefined
mission trajectory without any network-aware adaptation.

Under Hugging Coverage, network and LAA adaptations operate at different
timescales. The network beam configuration is updated every $5~\mathrm{s}$,
and LAA motion states are updated every $1~\mathrm{s}$. At each network
update, an exact-cover problem determines a set of beams that covers all
active LAA platforms while minimizing the sum of beam half-angles, with each
BS activating at most one beam. The resulting beam regions form Oases within
the configuration interval, and the remaining airspace is deliberately left
uncovered. The Oasis configuration is then shared with LAA platforms.

Informed of current and upcoming Oases, LAA platforms exploit limited
trajectory flexibility to improve their alignment with the Oases while
satisfying mission and safety constraints. This process repeats until all LAA
platforms complete their missions.

\begin{figure*}[h]
	\centering
	\includegraphics[width=0.9\textwidth]
	{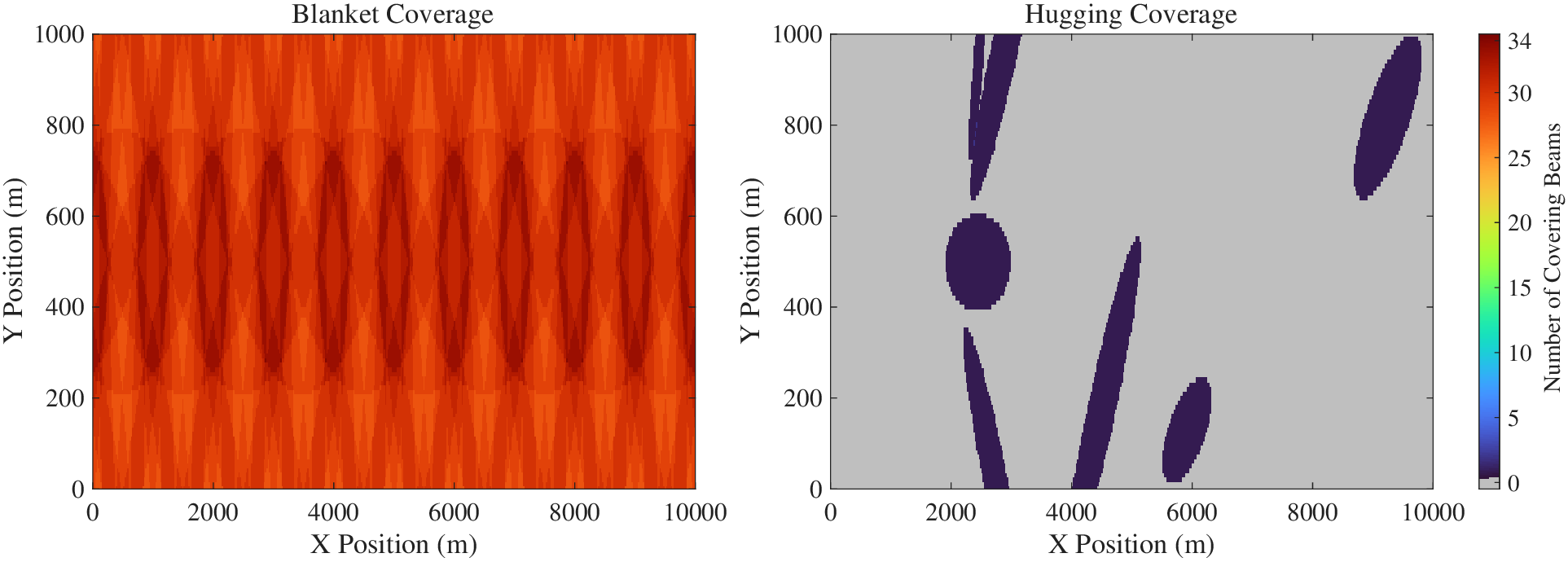}
	\caption{Instantaneous beam overlap
		at $500~\mathrm{m}$ under Blanket Coverage and
		Hugging Coverage.}
	\label{fig:beam_overlap}
\end{figure*}

\begin{figure*}[h]
	\centering
	\includegraphics[width=0.95\textwidth]
	{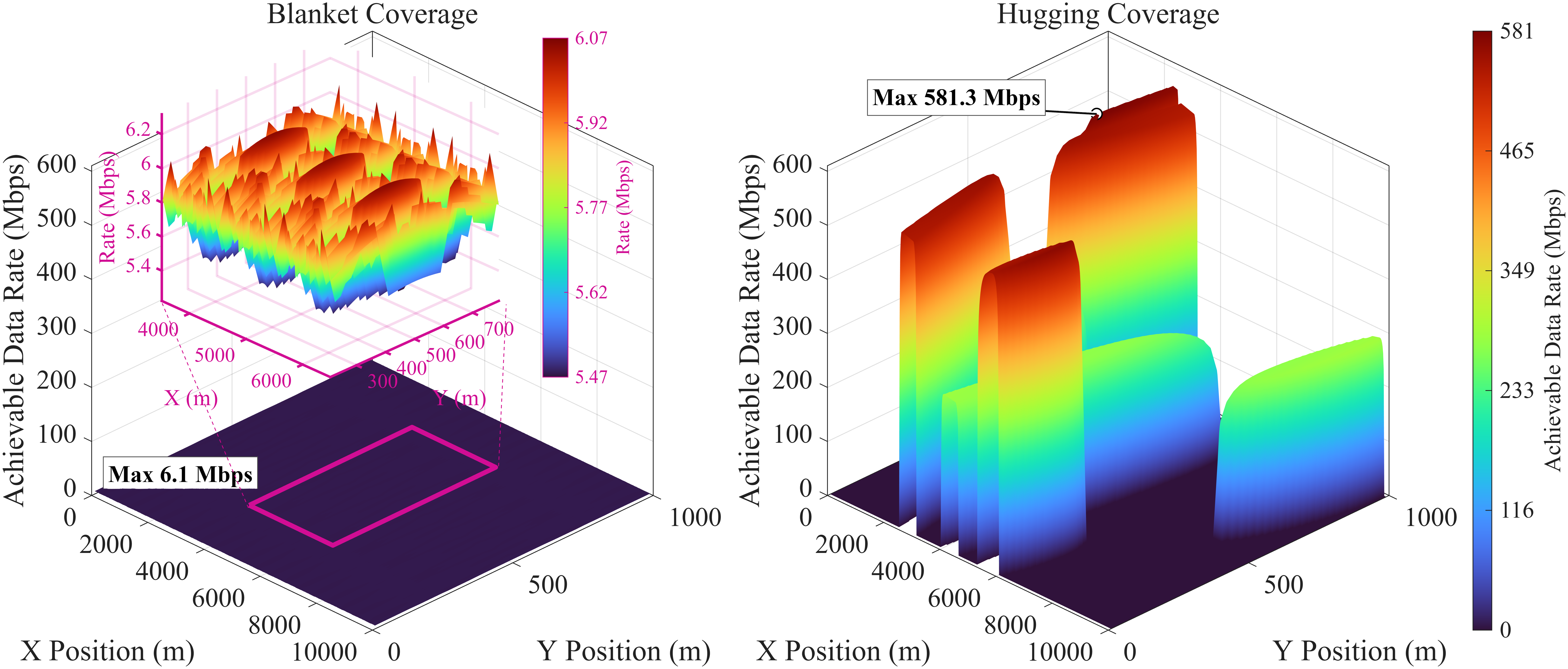}
	\caption{Instantaneous distribution of achievable data rate at $500~\mathrm{m}$
		under Blanket Coverage and Hugging Coverage. The inset in the Blanket Coverage
		panel magnifies the magenta-boxed region using a separate
		data-rate scale to reveal local variations.}
	\label{fig:rate_comparison}
\end{figure*}

\begin{figure}[ht]
	\centering
	\includegraphics[width=0.49\textwidth]{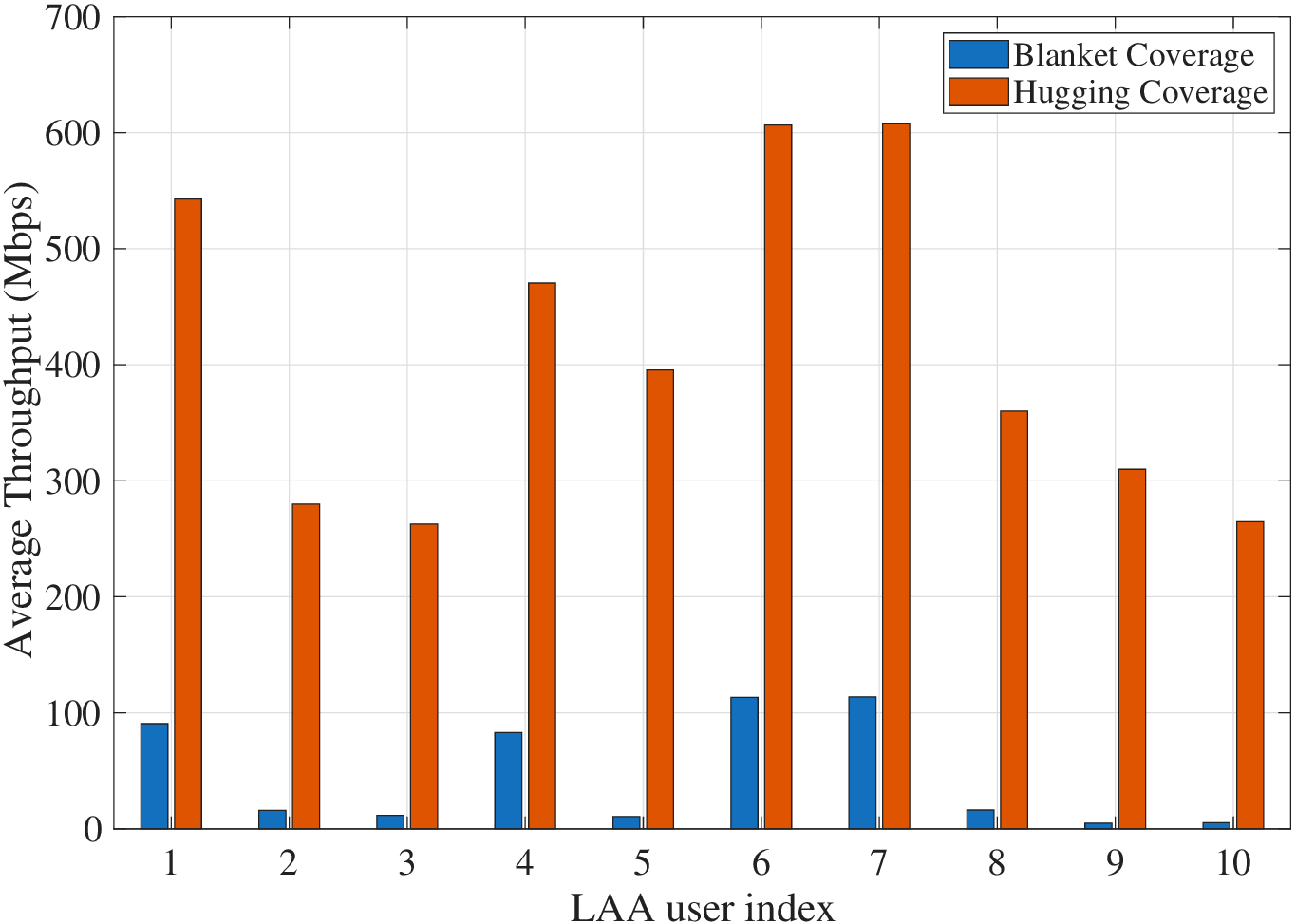}
	\caption{Average throughput of individual LAA platforms under
		Blanket Coverage and Hugging Coverage.}
	\label{fig:Avg_throughput}
\end{figure}

\subsection{Results and Discussion}

Figs.~\ref{fig:beam_overlap} and~\ref{fig:rate_comparison}
present two instantaneous spatial snapshots taken at the
same simulation time and at an altitude of $500~\mathrm{m}$.
Fig.~\ref{fig:beam_overlap} compares the number of beams covering each location under Blanket Coverage and Hugging Coverage. Under Blanket Coverage, the sky
is indeed blanketed, with each location simultaneously
covered by 28--34 beams. In contrast,
Hugging Coverage concentrates beams around mission-relevant
regions, leaving much of the airspace deliberately
uncovered. Most covered locations are illuminated by
only one beam, substantially reducing unnecessary overlap.

Fig.~\ref{fig:rate_comparison} shows the resulting
achievable data rate distribution at the same altitude.
Under the adopted frequency-division scheme, extensive
beam overlap fragments the available bandwidth,
limiting the peak rate under Blanket Coverage to
approximately $6.1~\mathrm{Mbps}$. By concentrating
bandwidth in the demand-shaped Oases, Hugging Coverage
raises the peak rate to approximately
$581.3~\mathrm{Mbps}$, nearly two orders of magnitude higher.

Fig.~\ref{fig:Avg_throughput} shows the time-averaged throughput of each of
the 10 LAA platforms. The mean throughput increases from $64.7~\mathrm{Mbps}$
under Blanket Coverage to $465.2~\mathrm{Mbps}$ under Hugging Coverage, a
$7.2$-fold improvement achieved even though large portions of the airspace
remain uncovered. Unlike the two spatial maps evaluated at $500~\mathrm{m}$
altitude, the throughput of each LAA is averaged over
its actual flight duration along its 3D trajectory,
accounting for any additional flight time caused by
trajectory adjustment.

Beyond these performance gains, the two patterns
involve different design tradeoffs. Blanket
Coverage decouples coverage configuration from LAA behavior. The network alone
shoulders the burden, so performance is less sensitive to uncertainty in LAA
locations and demand, but resources are spent indiscriminately. Hugging
Coverage couples the two sides through prediction, information sharing, and
adaptation. It trades additional computation and signaling overhead for far
more efficient matching between coverage supply and demand.

Overall, Hugging Coverage substantially reduces beam overlap and concentrates
communication capability in mission-relevant regions, thereby improving LAA
throughput through bidirectional network--LAA adaptation.

\section{Future Research Opportunities}
Several challenges remain before Hugging Coverage can be applied to
large-scale LAE networks. We outline three open directions.

Hugging Coverage relies on estimating where and when communication demand
is likely to occur, yet such estimates are inevitably imperfect. When actual
demand deviates from the prediction, the configured Oases may fall short, and
falling back to Blanket Coverage would forfeit the gains of demand-shaped
coverage. How to model the spatio-temporal structure of LAA demand, how to
quantify prediction uncertainty, and how to configure Oases robustly against
deviations all remain open. A particularly interesting question is how much
uncertainty Hugging Coverage can tolerate before its advantage over Blanket
Coverage disappears.

Scalability is another challenge. In large-scale LAE networks, the coverage
and mobility decisions of many LAA platforms and BSs are strongly coupled, and
coordinating them centrally may become prohibitive. Distributed, hierarchical,
and multi-timescale mechanisms are worth exploring, as are ways to preserve
service deadlines and fairness at scale. What information the network should
share with LAA platforms, in what form, and how often are also open questions,
and the answers may significantly shape the achievable adaptation gain.

Environment-aware implementation also deserves attention. Practical Oasis
configuration will benefit from 3D radio maps and low-altitude digital twins,
which can integrate propagation, mobility, network, and demand information.
How to construct and update such models efficiently, and how to incorporate
them into closed-loop coverage adaptation, remain open for study.

Beyond these directions, the bidirectional adaptation principle may apply
wherever demand is structured and flexible. We hope this article stimulates
further exploration along these lines.

\section{Conclusion}
Cellular coverage has followed the blanket logic since 2G, with the network
alone eliminating coverage holes everywhere. This paper argued that
low-altitude coverage should hug the sky, not blanket it, and proposed Hugging
Coverage, a prediction-informed coverage pattern built on bidirectional
network--LAA adaptation. The network translates probabilistic spatio-temporal
demand estimates into demand-shaped Oases and deliberately leaves demand-free
regions uncovered. Informed of the Oases, LAA platforms proactively adjust
their flight and transmission behavior to exploit them. A case study under
identical conditions showed that Hugging Coverage virtually eliminates beam
overlap, raises the peak rate from under $10$ to over $500~\mathrm{Mbps}$,
and improves the mean LAA throughput over sevenfold. These results demonstrate
the promise of mission-driven bidirectional network--LAA adaptation for the
low-altitude economy.

\bibliographystyle{IEEEtran}
\bibliography{IEEEabrv,magazine_coverage}

\begin{thebibliography}{10}
\providecommand{\url}[1]{#1}
\csname url@samestyle\endcsname
\providecommand{\newblock}{\relax}
\providecommand{\bibinfo}[2]{#2}
\providecommand{\BIBentrySTDinterwordspacing}{\spaceskip=0pt\relax}
\providecommand{\BIBentryALTinterwordstretchfactor}{4}
\providecommand{\BIBentryALTinterwordspacing}{\spaceskip=\fontdimen2\font plus
\BIBentryALTinterwordstretchfactor\fontdimen3\font minus
  \fontdimen4\font\relax}
\providecommand{\BIBforeignlanguage}[2]{{%
\expandafter\ifx\csname l@#1\endcsname\relax
\typeout{** WARNING: IEEEtran.bst: No hyphenation pattern has been}%
\typeout{** loaded for the language `#1'. Using the pattern for}%
\typeout{** the default language instead.}%
\else
\language=\csname l@#1\endcsname
\fi
#2}}
\providecommand{\BIBdecl}{\relax}
\BIBdecl

\bibitem{sheng2025agile}
S.~Zhou, B.~Xie, D.~Shen, W.~Feng, Z.~Jiang, and Z.~Niu, ``Agile coverage for
  low-altitude aerial intelligent networks: A blended hyper-cellular
  solution,'' \emph{China Communications}, vol.~22, no.~9, pp. 22--36, 2025.

\bibitem{zte}
M.~Sheng, X.~Chen, X.~Ma, and C.~Zhao, ``Reflections and prospects of wireless
  coverage expansion technologies for low-altitude economy,'' \emph{ZTE
  Technology Journal}, vol.~31, no.~1, pp. 48--52, 2025, originally published
  in Chinese.

\bibitem{cellular}
Y.~Zeng, J.~Lyu, and R.~Zhang, ``Cellular-connected uav: Potential, challenges,
  and promising technologies,'' \emph{{IEEE} Wireless Commun.}, vol.~26, no.~1,
  pp. 120--127, 2019.

\bibitem{wang2026shared}
Y.~Wang, W.~Feng, Y.~Chen, B.~Ren, Q.~Wu, and C.-X. Wang, ``Shared sky, shared
  spectrum: Coordinated satellite-5g networks for low-altitude economy,''
  \emph{arXiv preprint arXiv:2603.14196}, 2026.

\bibitem{what}
G.~Geraci, A.~Garcia-Rodriguez, M.~M. Azari, A.~Lozano, M.~Mezzavilla,
  S.~Chatzinotas, Y.~Chen, S.~Rangan, and M.~D. Renzo, ``What will the future
  of uav cellular communications be? a flight from 5g to 6g,'' \emph{{IEEE}
  Commun. Surveys Tuts.}, vol.~24, no.~3, pp. 1304--1335, 2022.

\bibitem{Network-Connected}
J.~Lyu and R.~Zhang, ``Network-connected uav: 3-d system modeling and coverage
  performance analysis,'' \emph{{IEEE} Internet Things J.}, vol.~6, no.~4, pp.
  7048--7060, 2019.

\bibitem{AntennaUptilt}
S.~J. Maeng, M.~M.~U. Chowdhury, {İ, Güvenç}, A.~Bhuyan, and H.~Dai, ``Base
  station antenna uptilt optimization for cellular-connected drone corridors,''
  \emph{{IEEE} Trans. Aerosp. Electron. Syst.}, vol.~59, no.~4, pp. 4729--4737,
  2023.

\bibitem{TrajectoryDesign}
Y.-J. Chen and D.-Y. Huang, ``Joint trajectory design and bs association for
  cellular-connected uav: An imitation-augmented deep reinforcement learning
  approach,'' \emph{{IEEE} Internet Things J.}, vol.~9, no.~4, pp. 2843--2858,
  2022.

\bibitem{predictive}
J.~Chen, B.~Li, H.~Sun, S.~Cui, and N.~Pappas, ``Predictive communications for
  low-altitude networks,'' \emph{IEEE Internet of Things Magazine}, vol.~9,
  no.~3, pp. 25--32, 2026.

\bibitem{OnDemandCoverage}
W.~Feng, Y.~Lin, Y.~Wang, J.~Wang, Y.~Chen, N.~Ge, S.~Jin, and H.~Zhu, ``Radio
  map-based cognitive satellite-uav networks towards 6g on-demand coverage,''
  \emph{{IEEE} Trans. on Cogn. Commun. Netw.}, vol.~10, no.~3, pp. 1075--1089,
  2024.

\bibitem{lineofsight}
M.~Gapeyenko, D.~Moltchanov, S.~Andreev, and R.~W. Heath, ``Line-of-sight
  probability for mmwave-based uav communications in 3d urban grid
  deployments,'' \emph{{IEEE} Trans. Wireless Commun.}, vol.~20, no.~10, pp.
  6566--6579, 2021.

\bibitem{PathLoss}
S.~Sun, T.~S. Rappaport, T.~A. Thomas, A.~Ghosh, H.~C. Nguyen, I.~Z. Kovács,
  I.~Rodriguez, O.~Koymen, and A.~Partyka, ``Investigation of prediction
  accuracy, sensitivity, and parameter stability of large-scale propagation
  path loss models for 5g wireless communications,'' \emph{{IEEE} Trans. Veh.
  Technol.}, vol.~65, no.~5, pp. 2843--2860, 2016.

\bibitem{ChinaMobile3DCoverage}
\BIBentryALTinterwordspacing
{China Mobile}, {Huawei Technologies} \emph{et~al.}, ``3{D} coverage network
  for uavs based on 5{G} communications technology,'' China Mobile, Tech. Rep.,
  Sep. 2021, originally published in Chinese. [Online]. Available:
  \url{https://www.sgpjbg.com/baogao/65760.html}
\BIBentrySTDinterwordspacing

\bibitem{WangBSCooperation}
Z.~Wang and J.~Zheng, ``Performance modeling and analysis of base station
  cooperation for cellular-connected uav networks,'' \emph{{IEEE} Trans. Veh.
  Technol.}, vol.~71, no.~2, pp. 1807--1819, 2022.

\bibitem{SAGIN}
J.~Liu, Y.~Shi, Z.~M. Fadlullah, and N.~Kato, ``Space-air-ground integrated
  network: A survey,'' \emph{{IEEE} Commun. Surveys Tuts.}, vol.~20, no.~4, pp.
  2714--2741, 2018.

\end{thebibliography}

\end{document}